\documentclass[10pt,twocolumn,amsmath,amssymb,aps,prl,nolongbibliography,
               floatfix,footinbib]{revtex4-2}
\usepackage{graphicx,bm,mathtools,mathrsfs}
\usepackage{dcolumn,amstext,color}
\usepackage{tikz}
\usetikzlibrary{arrows.meta,calc,positioning,shapes,
                decorations.markings,decorations.pathmorphing}
\definecolor{linkblue}{RGB}{22,67,123}
\usepackage[colorlinks=true,linkcolor=linkblue,citecolor=linkblue,
            urlcolor=linkblue]{hyperref}
\usepackage{orcidlink}

\hypersetup{
  pdftitle={Modular Structure of One-Loop Superstring Correlators from Constant Background Fields},
  pdfauthor={Song He, Yuchen Yang and Yong Zhang}
}
\newcommand{\prlsec}[1]{\par\addvspace{.65\baselineskip}\noindent
  \textbf{#1.}---\ignorespaces}
\newcommand{\prlsubsec}[1]{\par\addvspace{.35\baselineskip}\noindent
  \textit{#1.}---\ignorespaces}

\newcommand{\tr}{\operatorname{tr}}
\usepackage{booktabs}
\begin{document}

\author{Song He\textsuperscript{a,b}
\!\orcidlink{0000-0002-9534-3844}}
\email{songhe@itp.ac.cn}

\author{Yuchen Yang\textsuperscript{c,d}
\!\orcidlink{0009-0009-4094-4595}}
\email{2511690096@nbu.edu.cn}

\author{Yong Zhang\textsuperscript{c,d}
\!\orcidlink{0000-0002-3522-0885}}
\email{zhangyong1@nbu.edu.cn}

\affiliation{
\textsuperscript{a}New Cornerstone Laboratory,
Institute of Theoretical Physics,
Chinese Academy of Sciences,
Beijing 100190, China
\\
\textsuperscript{b}School of Fundamental Physics and Mathematical Sciences,
Hangzhou Institute for Advanced Study and ICTP-AP,
University of Chinese Academy of Sciences,
Hangzhou 310024, China
\\
\textsuperscript{c}Institute of Fundamental Physics and Quantum Technology
\& School of Physical Science and Technology,
Ningbo University, Ningbo, Zhejiang 315211, China
\\
\textsuperscript{d}Zhejiang Key Laboratory of Extreme Universe,
Ningbo University, Ningbo, Zhejiang 315211, China
}

\title{Modular Structure of One-Loop Superstring Correlators\texorpdfstring{\\}{ }from Constant Background Fields}

\begin{abstract}
How much information about gluon scattering can a constant Abelian field retain?
We show that the one-loop open-string vacuum diagram generates a family of
ten-dimensional scattering tensors at every excitation level.
At each even field order the highest allowed power of proper time selects the
sector of maximal explicit modular weight in a fixed Laurent expansion
of the parity-even correlator before integration.
For every even $n\geq8$, varying helicities at fixed four-dimensional
complex on-shell momenta resolves all modular forms of weight $n-4$.
At sixteen points, flipping two helicities isolates the modular
discriminant in a difference that vanishes in the field-theory limit.
\end{abstract}
\maketitle
\lefthyphenmin=2\relax
\righthyphenmin=3\relax

\prlsec{Introduction}
A vacuum diagram in a constant electromagnetic field has no
external legs. Yet its weak-field expansion generates low-energy
photon amplitudes~\cite{Reuter:1996zm,Martin:2003gb,Ahmadiniaz:2023jwd,Lopez-Lopez:2024kfi}.
At leading order in momenta, each photon enters through its
field strength. Replacing the background by a sum of plane-wave
field strengths and retaining each wave once recovers the
scattering tensor. For open strings, the annulus modulus
lets us resolve individual excitation levels.

\begin{figure*}[t]
\centering
\definecolor{brink}{HTML}{153453}
\definecolor{brsea}{HTML}{006D74}
\definecolor{brred}{HTML}{AE431C}
\begin{tikzpicture}[x=1cm,y=1cm,>=Stealth,every node/.style={font=\small,text=brink,inner sep=1pt}]
\path[use as bounding box] (0,0) rectangle (17.0,2.80);
\begin{scope}[shift={(1.45,1.36)}]
\fill[brsea!9,even odd rule] (0,0) circle (1.03) (0,0) circle (.46);
\draw[brink,line width=.75pt] (0,0) circle (.46);
\draw[brsea,line width=1.9pt] (0,0) circle (1.03);
\foreach \a in {18,138,258}{
\draw[brsea,->,line width=1.2pt] (\a:1.03) arc (\a:\a+34:1.03);}
\node at (0,0) {$T$};
\node[text=brsea] at (0,-.74) {$\epsilon\boldsymbol b$};
\end{scope}
\node[font=\small\bfseries] at (4.50,2.28) {Constant field};
\node at (4.50,1.58) {$\mathcal I_{\rm ev}(\epsilon\boldsymbol b,T)$};
\node[text=brsea] at (4.50,.90) {Select $\epsilon^8(2T)^4$};
\node at (4.50,.34) {and polarize};
\draw[brsea,->,line width=.8pt] (5.90,1.41)--(6.80,1.41);
\node[font=\small\bfseries] at (8.50,2.28) {Eight gluons};
\node at (8.50,1.38) {$\displaystyle G_4(\tau)\,\mathcal S_8$};
\node at (8.50,.55) {$f_i=k_i\wedge e_i$};
\draw[brred,->,line width=.8pt] (11.10,1.41)--(10.20,1.41);
\node[font=\small\bfseries] at (12.55,2.28) {Scattering};
\node at (12.55,1.58) {$\mathcal K_8(z_i,\ell,\tau)$};
\node[text=brred] at (12.55,.90) {Select explicit};
\node[text=brred] at (12.55,.34) {weight four};
\begin{scope}[shift={(15.61,1.36)}]
\fill[brink!6,even odd rule] (0,0) circle (.91) (0,0) circle (.39);
\draw[brink,line width=.75pt] (0,0) circle (.39) (0,0) circle (.91);
\foreach \a in {0,45,...,315}{
 \draw[brink,line width=.75pt] (\a:.91)--(\a:1.27);
 \fill[brred] (\a:.91) circle (.076);}
\node[anchor=east] at (134:1.21) {$k_1$};
\node[anchor=west] at (46:1.21) {$k_3$};
\node[anchor=west] at (315:1.21) {$k_5$};
\node[anchor=east] at (225:1.21) {$k_7$};
\end{scope}
\end{tikzpicture}
\caption{The same eight-gluon tensor from a uniform boundary field (left)
and eight vertex insertions (right). The minus sign in Eq.~\eqref{extract} fixes the relative normalization.}
\label{compare}
\end{figure*}
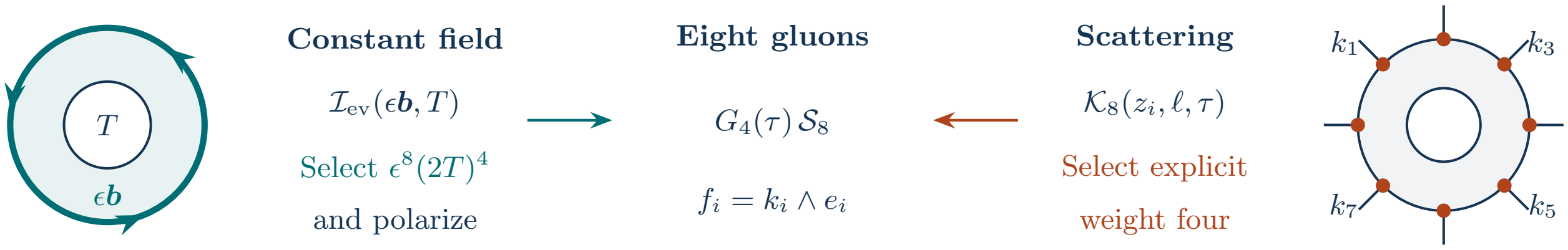

Andreev and Tseytlin expressed the generating functional for
non-Abelian vector scattering as the expectation value of a
supersymmetric Wilson loop on the string boundary~\cite{Andreev:1988bz}.
Supersymmetric path ordering supplies the contact terms required
by gauge invariance~\cite{Tseytlin:1997csa}. The momentum expansion of the renormalized
functional gives the effective action~\cite{Andreev:1988bz,AndreevTseytlin1988NPB}. Here we specialize the
background to a single constant Abelian field and keep the
annulus modulus fixed~\cite{BK,Tseytlin}. The vacuum diagram then
has no record of where individual gluons were inserted
(Fig.~\ref{compare}). Which terms of a scattering correlator
can we recover \emph{before} integrating over the insertion points?

At one loop the chiral correlator depends on the punctures,
the loop momentum and the modulus $\tau$~\cite{GreenSchwarzBrink1982,MafraSchlotterer2014,LeeSchlotterer2018,MafraSchlotterer2019PartI,MafraSchlotterer2019PartII}.
Some terms depend on the worldsheet only through a holomorphic
modular form. These terms have no collision poles. At eight
points, for example, the pure-spinor construction of
Ref.~\cite{MafraSchlotterer2019PartIII} left the coefficient of
the Eisenstein series $G_4$ undetermined. The field-theory limit
probes the constant Fourier term~\cite{GeyerGuoMonteiroRen2025,MonteiroRen2026}.
This fixes the coefficient of $G_4$. At sixteen points,
a cusp form is also allowed. Its constant term vanishes,
so the field-theory limit alone cannot establish whether
it contributes for on-shell gluons.

In this Letter, we show how a constant field recovers precisely
the sector of maximal explicit modular weight in a Laurent
expansion of closed fermion cycles. The cycles reproduce
both determinants of the annulus, including the bosonic one.
Four-dimensional gluons distinguish every allowed modular
form in this sector. At sixteen points we isolate the
contribution invisible to field theory by changing just two
helicities at fixed momenta.

\prlsec{Open strings in a constant field}
A constant Abelian field on one boundary changes the boundary
conditions of the open string while leaving the bulk theory free.
In ten Euclidean dimensions the field decomposes into five
two-dimensional blocks. In each plane the boundary conditions
mix the two coordinates by a rotation with eigenvalues
$(1\pm ib_i)/(1\mp ib_i)=e^{\pm2i\alpha_i}$.
Thus the dimensionless field $b_i$ sets the twist angle
$\alpha_i=\arctan b_i$~\cite{Abouelsaood:1986gd,Bachas:1992bh,Tseytlin}.
For propagation over proper time $T$ put
$\tau=iT$, $q=e^{2\pi i\tau}$ and $y_i=2T\alpha_i$.
For even spin structure $\nu=2,3,4$ the factor per plane is
\begin{equation}
 \phi_\nu(y)=
 \underbrace{\frac{\xi\theta_1'(0)}{\theta_1(\xi)}}_{\rm bosons}
 \underbrace{\frac{\theta_\nu(\xi)}{\theta_\nu(0)}}_{\rm fermions},
 \label{plane}
\end{equation}
where $\xi=y/(2\pi i)$ in theta functions of modular parameter $\tau$.
With the measure and overall normalization removed, the
even-spin vacuum integrand is~\cite{BK,Tseytlin}
\begin{align}
 \mathcal I_{\rm ev}(\boldsymbol b,T)
 &=-\frac{1}{(2T)^4}\prod_i\frac{b_i}{\alpha_i}\,
   \mathscr A(2T\boldsymbol\alpha;iT),\nonumber\\
 \mathscr A(\boldsymbol y;\tau)
 &=-\sum_{\nu=2}^4 w_\nu\prod_{i=1}^5\phi_\nu(y_i).
 \label{vac}
\end{align}
The background generating function $\mathscr A$ uses spin weights $w_\nu=(-1)^\nu(2\pi i)^4\theta_\nu(0)^4/\theta_1'(0)^4$.
We use the Euclidean continuation of Ref.~\cite{Tseytlin}
and take zero fields by continuity.

At fixed $\boldsymbol y$ the spin sum is a series in integer
powers of $q$. Its constant term comes from the massless
multiplet and $[q^L]$ for $L>0$ probes the open-string
oscillators at excitation level $L$.

Which part of the weak-field response is independent of lower
orders? Scale $\boldsymbol b\to\epsilon\boldsymbol b$ and count
powers of $T$ at each level, leaving $q^L=e^{-2\pi LT}$ intact.
A term of degree $m$ in $\mathscr A$ carries $(2T)^{m-4}$.
Since $\alpha_i=\epsilon b_i+O(\epsilon^3)$ and
$\epsilon b_i/\alpha_i=1+O(\epsilon^2)$, nonlinear corrections
raise the field order without increasing this power.
Thus at order $\epsilon^n$ only the degree-$n$ term can contribute
to $(2T)^{n-4}$. For one nonzero field the theta expansion gives
\begin{equation}
 \mathcal I_{\rm ev}=-\tfrac18 b(\arctan b)^3+O(b^8)
 =-\tfrac18 b^4+\tfrac18 b^6+O(b^8).
 \label{six}
\end{equation}
The $b^6$ term is nonzero, yet it comes entirely from expanding
the angle in the quartic response. The distinction is visible
in the coefficients of the highest allowed powers,
\begin{equation}
\begin{array}{c|ccc}
 n &4&6&8\\ \hline
 [b^n(2T)^{n-4}]\mathcal I_{\rm ev}
 &-1/8&0&-3G_4(\tau)/128
\end{array}
\label{oneplane}
\end{equation}
Here $G_4$ is the weight-four Eisenstein series, with
$720G_4=1+240q+\cdots$. At this order the first excited level
contributes $240$ times the massless coefficient.

At fixed $\boldsymbol y$ the constant Fourier term gives the heat kernel
of maximally supersymmetric Yang--Mills theory (SYM)~\cite{CT,Tseytlin},
\begin{equation}
 \mathscr H_{\rm SYM}=[q^0]\mathscr A=2A_{\rm orb}(V-S),
 \label{heat}
\end{equation}
with $A_{\rm orb}=\prod_i[(y_i/2)/\sinh(y_i/2)]$,
$V=2\sum_i\cosh y_i-2$ and $S=8\prod_i\cosh(y_i/2)$.
The orbital factor $A_{\rm orb}$ is common to all states.
The $-2$ in the vector trace $V$ subtracts the ghosts,
while $S$ collects the parity-even spinor contribution. At zero field
both traces equal eight. The pattern in Eq.~\eqref{oneplane} reappears in gluon scattering.
The weight-two term vanishes at six points, and $G_4$
enters at eight.

\par\goodbreak
\prlsec{One-loop gluon correlators}
Consider $n$ gluons of momenta $k_i$ and polarizations $e_i$
at distinct punctures $z_i$. Let $\mathcal K_n$ denote the
parity-even chiral correlator with the Koba--Nielsen factor
stripped off. We fix its overall normalization at four points below.
In the Ramond--Neveu--Schwarz formulation the vertex
with linearized field strength $f_i=k_i\wedge e_i$ is proportional to
\begin{equation}
 :\!\left(ie_i\cdot\partial\mathsf X+
 \tfrac12 f_{i,\mu\nu}\psi^\mu\psi^\nu\right)e^{ik_i\cdot\mathsf X}\!: .
 \label{vertex}
\end{equation}
The $\partial\mathsf X$ term gives bosonic contractions and
dependence on the loop momentum $\ell$.
Wick contractions of the fermion bilinears form closed cycles.
A directed cycle $C=(i_1,\ldots,i_m)$ contributes
$-\tfrac12\tr(f_{i_1}\cdots f_{i_m})$ times a product of
fermion propagators. Such traces also occur in worldline
integrands~\cite{Schubert:1997ph,Ahmadiniaz:2021fey}.
At even spin structure $\nu$ the propagator product is
$W_C(\Omega_\nu)$, where $\Omega_\nu$ is a half-period and
\begin{equation}
 W_C(\eta)=\prod_{(ij)\in C} F(z_i-z_j,\eta)
 =\sum_{r\geq0}\eta^{r-m}V_r(C).
 \label{cycle}
\end{equation}
The Kronecker--Eisenstein kernel $F(z,\eta)=\eta^{-1}+O(1)$
gives $V_0=1$. Phases cancel around the cycle,
so $W_C$ is elliptic in $\eta$. Its principal part and constant
term determine the expansion~\cite{Dolan:2007eh,BroedelMafraMatthesSchlotterer2015,Tsuchiya:2017joo,Tsuchiya,DHoker:2025jgb}
\begin{equation}
 W_C(\Omega_\nu)=\sum_{r=0}^m V_r(C)h_{m-r}(x_\nu),
 \quad x_\nu=\wp(\Omega_\nu).
 \label{split}
\end{equation}
Here $\wp$ has periods $2\pi i,2\pi i\tau$. For $j\geq2$, $h_j$
evaluates at $\Omega_\nu$ the elliptic function with sole pole at zero
and expansion $\eta^{-j}+O(\eta)$. The vanishing Laurent constant
fixes our convention. Thus $h_0=1$, $h_{\rm odd}=0$, $h_2=x$ and
$h_4=x^2-6G_4$. We normalize $G_{2j}$ by
$[q^0]G_{2j}=-B_{2j}/(2j)!$ for $j\geq2$.

All cycles share a spin structure. The three $x_\nu$ are roots of
$p(x)=x^3-15G_4x-35G_6$, so interpolation gives the spin sum
\begin{equation}
 \mathfrak S[A]=\sum_{\nu=2}^4\frac{A(x_\nu)}{p'(x_\nu)}
 =[x^2](A\bmod p).
 \label{spin}
\end{equation}
For example, take the two-cycles $(1,2)$ and $(3,4)$.
Equation~\eqref{split} gives
\[
 W_{(ij)}(\Omega_\nu)=x_\nu+V_2(i,j),\quad
 V_2(i,j)=-\wp(2\pi i z_{ij}),
\]
where $z_{ij}=z_i-z_j$. Since $\mathfrak S$ annihilates $1$
and $x$ and sends $x^2$ to one,
\begin{equation}
 \mathfrak S[(x+V_2(1,2))(x+V_2(3,4))]=1 .
 \label{twocycles}
\end{equation}
Each two-cycle separately would give zero. Summing their
product at a common spin structure leaves a nonzero contribution
independent of all four positions.

The total worldsheet weight is $n-4$, including the $V_r$
and the bosonic contractions. We call the weight carried by
the spin sum of the $h_j$ factors alone the \emph{explicit
modular weight} $w$. We keep the remaining factors intact.
The zero Laurent constant in Eq.~\eqref{split} matters here.
Moving a constant between $h_m$ and $V_m$ would preserve
$W_C$ but could change the separation by $w$.
Each $h_j$ has weight $j$ and $1/p'(x_\nu)$ has weight $-4$. With $m_F$ fermion bilinears and
$R=\sum_C r_C$ this gives
\begin{equation}
 w=m_F-R-4\leq n-4.
 \label{bound}
\end{equation}
Equality requires a fermion bilinear at every vertex and $V_0$
on every cycle. All dependence on punctures and loop momentum
therefore drops out. Denote the part of explicit weight $w$ at $n$ points by
$\mathcal K_{n;w}$. For even $n\geq4$ the top sector is
\begin{equation}
 \mathcal K_{n;n-4}(f_1,\!\ldots,\!f_n;\tau)
 =\sum_{\alpha=1}^{d} M_\alpha(\tau)T_{n,\alpha}(f_1,\!\ldots,\!f_n).
 \label{sector}
\end{equation}
The $M_\alpha$ form a basis of the weight-$(n-4)$ space
$M_{n-4}$ for $\mathrm{SL}_2(\mathbb Z)$, of dimension $d$.
Summing all labeled cycle covers makes the \emph{modular kinematic
tensors} $T_{n,\alpha}$ symmetric. Each is linear in every $f_i$.

Symmetry lets us evaluate all slots on a single antisymmetric
matrix $X$ and recover the individual fields later. Write $X^n$ for
these coincident arguments. A cycle of length $m$ now contributes
$-\tfrac12\tr(X^m)h_m$. Summing unordered collections of cycles,
with $1/m$ removing cyclic rotations, gives
\begin{align}
 Z(\epsilon,X)&=\exp\!\left[-\frac12
 \sum_{m\geq2\ {\rm even}}\frac{\epsilon^m}{m}\tr(X^m)h_m\right],
 \nonumber\\
 \mathscr K_{\rm top}(\epsilon X;\tau)
 &=-\mathfrak S[Z]\!=\!
 \sum_{n=4,6,\ldots}\frac{\epsilon^n}{n!}
 \mathcal K_{n;n-4}(X^n;\tau).
 \label{gen}
\end{align}
At four points the pair of two-cycles and the single four-cycle give
\begin{equation}
 \mathcal K_{4;0}(X^4)=-\tfrac34(\tr X^2)^2+3\tr X^4=t_8(X^4).
 \label{fourpt}
\end{equation}
This fixes the sign in Eq.~\eqref{gen}. Since $M_2=\{0\}$, $\mathcal K_{6;2}=0$.
At eight and ten points we obtain $G_4\mathcal S_8$ and
$G_6\mathcal H_{10}$. The End Matter expresses both tensors
in terms of $t_8$, traces and determinants.
Since $G_4,G_6$ freely generate the ring of holomorphic
modular forms~\cite{ZagierMF}, each nonnegative solution of
$4a+6b=n-4$ gives one basis monomial $G_4^aG_6^b$.
At twelve and fourteen points there is still only one,
with $G_8=\tfrac37G_4^2$ and $G_{10}=\tfrac5{11}G_4G_6$ in our
normalization~\cite{BroedelMafraMatthesSchlotterer2015}.
At sixteen points $G_4^3$ and $G_6^2$ are independent.
Their kinematic coefficients could still be proportional on shell.
\prlsec{From constant backgrounds to scattering}
We can now
compare one eigenvalue pair $\pm y$ of $\epsilon X$ with one
plane of the vacuum diagram. The pair contributes $2y^{2r}$
to $\tr[(\epsilon X)^{2r}]$. Its factor in Eq.~\eqref{gen}
reproduces both determinants of Eq.~\eqref{plane},
\begin{equation}
 \exp\!\left[-\sum_{r\geq1}\frac{y^{2r}}{2r}h_{2r}(x_\nu)\right]
 =\frac{\xi\theta_1'(0)}{\theta_1(\xi)}
  \frac{\theta_\nu(\xi)}{\theta_\nu(0)}
 =\phi_\nu(y).
 \label{det}
\end{equation}
Why does a sum of fermion contractions reproduce a bosonic
determinant? Let $\Lambda=2\pi i(\mathbb Z+\tau\mathbb Z)$.
For even $m\geq2$ the zero-constant prescription gives
\begin{equation}
 h_m(x_\nu)=\Omega_\nu^{-m}+\sum_{\lambda\in\Lambda\setminus\{0\}}
 \big[(\lambda+\Omega_\nu)^{-m}-\lambda^{-m}\big].
 \label{latticemain}
\end{equation}
The shift carries the spin structure, and the unshifted
term removes the Laurent constant. At $m=2$ we keep
the absolutely convergent difference together. To see the
two determinants emerge, take the second logarithmic
derivative of Eq.~\eqref{plane}. The additive constants in
the two theta derivatives cancel, giving
\begin{equation}
 \partial_y^2\log\phi_\nu(y)=
 \wp(y)-y^{-2}-\wp(y+\Omega_\nu).
 \label{logderiv}
\end{equation}
By Eq.~\eqref{latticemain} the coefficient of $y^{2r-2}$ on
the right is $-(2r-1)h_{2r}(x_\nu)$. Integrating twice with
$\phi_\nu(0)=1$ and $\phi_\nu'(0)=0$ proves Eq.~\eqref{det}.
Thus the bosonic determinant comes from the unshifted lattice
subtraction in the fermion cycles.

The spin weights also agree, $1/p'(x_\nu)=w_\nu$. Hence for
$X_b$ with eigenvalues $\pm b_i$,
\begin{equation}
 \mathscr K_{\rm top}(X_b;\tau)=\mathscr A(\boldsymbol b;\tau).
 \label{match}
\end{equation}
To return to the physical boundary field we restore the
twist angles and the prefactor in Eq.~\eqref{vac},
\begin{equation}
 \mathcal I_{\rm ev}(\boldsymbol b,T)=
 -\frac{1}{(2T)^4}\prod_i\frac{b_i}{\alpha_i}
 \,\mathscr K_{\rm top}(2T\boldsymbol\alpha;iT),
 \label{master}
\end{equation}
where a vector argument specifies one eigenvalue per pair.
The power of $T$ now distinguishes the genuine $n$-field
response from the expansion of lower-order terms.
At each excitation level $L$ we obtain
\begin{equation}
 [q^L\epsilon^n(2T)^{n-4}]\mathcal I_{\rm ev}(\epsilon\boldsymbol b,T)
 \!=\!-\frac{1}{n!}[q^L]\mathcal K_{n;n-4}(X_b^n;\tau).
 \label{extract}
\end{equation}
This explains the pattern in Eq.~\eqref{oneplane}. At six points $M_2=\{0\}$, so the $b^6(2T)^2$
term vanishes. At eight points,
$\mathcal S_8(X_b^8)/8!=3b^8/128$ for one plane, which accounts for the $G_4$ term in
the vacuum diagram. The constant terms
$\mathcal S_8/720$ and $-\mathcal H_{10}/30240$ reproduce the
$G_4$ contribution at eight points and the $G_6$ contribution
at ten points in the one-loop Bern--Carrasco--Johansson
(BCJ) numerators of Ref.~\cite{PaperI}.

Each momentum in Eq.~\eqref{sector} enters only through
$f_i=k_i\wedge e_i$. To recover the individual gluons,
set $X=\sum_i a_i f_i$.
By symmetry the $n!$ permutations contribute equally,
\begin{equation}
 \frac{[a_1\cdots a_n]}{n!}\mathcal K_{n;n-4}(X^n)
 =\mathcal K_{n;n-4}(f_1,\ldots,f_n).
 \label{polarize}
\end{equation}
This polynomial identity extends from generic diagonalizable
matrices to all field strengths, including null external states.

\prlsec{Four-dimensional helicities}
Polarization treats the $f_i$ as independent matrices.
For gluons we need $k_i^2=k_i\cdot e_i=0$ and $\sum_i k_i=0$.
We show that the modular kinematic tensors remain
linearly independent even for four-dimensional on-shell
gluons.
Write the four-dimensional field as $X=X_++X_-$.
The two chiral parts have quadratic invariants
$P=\tr(X_+^2)/4=u^2$ and $Q=\tr(X_-^2)/4=v^2$.
The eigenvalues of $X$ on vectors are $\pm(u+v),\pm(u-v)$.
Thus only two planes in the background are active. With
$y_1=u+v$ and $y_2=u-v$ in Eq.~\eqref{vac}, the Riemann
theta identity and elliptic addition give
\begin{equation}
 \mathscr K_{\rm 4D}=
 \frac{2(u^2-v^2)}{\wp(v)-\wp(u)}
 =\frac{2PQ}{1-\sum_{a,b\geq1}c_{a+b}P^aQ^b},
 \label{four}
\end{equation}
where $c_j=(2j-1)G_{2j}$. In particular,
\begin{equation}
 \mathscr K_{\rm 4D}=2PQ+6G_4P^2Q^2+10G_6P^2Q^2(P+Q)+\cdots .
 \label{lowfour}
\end{equation}
Each $P$ pairs two positive-helicity fields and each $Q$ two
negative-helicity fields. We read off $(2,2)$ at four points,
no degree-six term, $(4,4)$ at eight points and $(4,6)$
and $(6,4)$ at ten. Beyond $2PQ$ the series is divisible by
$P^2Q^2$. Hence each helicity occurs an even number of times
and at least four times, consistent with the field-theory
limit~\cite{Buchbinder:1999jn,Chen:2015hpa,Bianchi:2015cta}.

To isolate $C_{ab}=[P^aQ^b]\mathscr K_{\rm 4D}$, put $m=a+b=n/2$
momenta along each of two nonorthogonal null directions.
The scales $1,\ldots,1,1-m$ conserve momentum in each
group. Give $a$ gluons in each group positive helicity and
$b$ negative. Each plane wave has vanishing quadratic
invariants, so only cross terms contribute to $P$ and $Q$.
With the polarizations in the End Matter each pair must
join the two groups and have equal helicity. Counting the
$a!b!$ matchings and $a!b!$ orderings gives
\begin{equation}
 \mathcal K_{n;n-4}^{(2a,2b)}
 =(m-1)^2(a!b!)^2(-1/4)^m\, C_{ab}.
 \label{rowfactor}
\end{equation}
The prefactor is nonzero. We can therefore realize every
row at the \emph{same} momenta. Collinearity causes no
singularity in this polynomial sector.

For every even $n\geq8$ these rows span $M_{n-4}$. With one
row per helicity assignment and one column per $T_{n,\alpha}$
in Eq.~\eqref{sector}, the evaluation matrix satisfies
\begin{equation}
 \operatorname{rank} C_n^{\rm 4D,on\text{-}shell}
 =\dim M_{n-4}.
 \label{rank}
\end{equation}
Four-dimensional trace identities can simplify individual
tensors, but they remove no modular direction.
The End Matter proves this by first realizing every form
in $M_{n-4}$ as a spin sum with one half-period marked.
A triangular change of helicity rows then shows that the
coefficients of Eq.~\eqref{four} span the image of that sum.
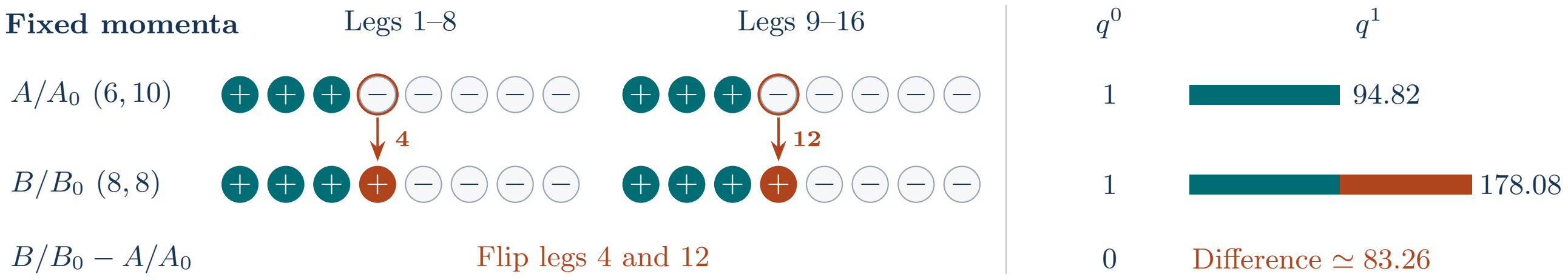
\begin{figure*}[t]
\centering
\definecolor{testink}{HTML}{153453}
\definecolor{testsea}{HTML}{006D74}
\definecolor{testred}{HTML}{AE431C}
\begin{tikzpicture}[x=1cm,y=1cm,>=Stealth,every node/.style={font=\small,text=testink,inner sep=.6pt}]
\path[use as bounding box] (0,0) rectangle (17.0,3.18);
\node[anchor=west,font=\small\bfseries] at (.06,2.88) {Fixed momenta};
\node at (4.40,2.88) {Legs $1$--$8$};
\node at (8.77,2.88) {Legs $9$--$16$};
\draw[black!22] (11.0,.14)--(11.0,3.08);
\node[font=\small\bfseries] at (12.13,2.88) {$q^0$};
\node[font=\small\bfseries] at (14.96,2.88) {$q^1$};
\foreach \y/\nm/\np/\lab in {2.10/A/3/{(6,10)},1.12/B/4/{(8,8)}}{
\node[anchor=west] at (.12,\y) {$\nm/\nm_0\ \lab$};
\foreach \x in {2.65,7.02}{
\foreach \j in {1,...,8}{
\pgfmathsetmacro{\xx}{\x+.5*(\j-1)}
\ifnum\j>\np
 \draw[testink!45,fill=testink!4] (\xx,\y) circle (.196);
 \node at (\xx,\y) {$-$};
\else
 \ifnum\j<4 \fill[testsea] (\xx,\y) circle (.202);
 \else \fill[testred] (\xx,\y) circle (.202);\fi
 \node[text=white] at (\xx,\y) {$+$};
\fi}}
\node at (12.13,\y) {$1$};
\fill[testsea] (13.00,\y-.107) rectangle (14.64,\y+.107);
}
\foreach \x in {4.15,8.52}{
\draw[testred,->,line width=.75pt] (\x,1.85)--(\x,1.37);
\draw[testred,line width=.75pt] (\x,2.10) circle (.216);
\ifdim\x cm<6cm
 \node[font=\scriptsize\bfseries,text=testred] at (\x+.27,1.62) {4};
\else
 \node[font=\scriptsize\bfseries,text=testred] at (\x+.31,1.62) {12};
\fi}
\fill[testred] (14.64,1.013) rectangle (16.08,1.227);
\node[anchor=west] at (14.75,2.10) {$94.82$};
\node[anchor=west] at (16.13,1.12) {$178.08$};
\node[text=testred] at (6.50,.31) {Flip legs 4 and 12};
\node at (12.13,.31) {$0$};
\node[anchor=west,text=testred] at (13.0,.31) {Difference $\simeq83.26$};
\node[anchor=west] at (.12,.31) {$B/B_0-A/A_0$};
\end{tikzpicture}
\caption{Only legs $4$ and $12$ change helicity. All sixteen momenta stay fixed.
Each row is normalized by its own field-theory value.
The common Eisenstein contribution (teal) cancels in the difference.
The excess at the first excited level (orange) fixes the coefficient
of $\Delta$. Values in the last column are rounded.}
\label{diagnostic}
\end{figure*}

\prlsec{Sixteen gluons beyond the field-theory limit}
Through fourteen points the constant term fixes every
nonzero even-point tensor of maximal explicit weight.
At sixteen points $M_{12}$ has a basis consisting of
the normalized Eisenstein series and the discriminant,
\begin{align}
 E_{12}&=G_{12}/[q^0]G_{12}=1+\tfrac{65520}{691}q+\cdots,\nonumber\\
 \Delta&=q\prod_{j\geq1}(1-q^j)^{24}=q-24q^2+\cdots .
 \label{basis}
\end{align}
The heat kernel fixes the tensor multiplying
$E_{12}$, while $\Delta$ vanishes in the field-theory limit.

A scalar spin sum already contains both structures.
In the notation of Ref.~\cite{BroedelMafraMatthesSchlotterer2015},
the result below Eq.~(5.16) is $F_{12}=627e_{12}+9e_4^3$.
Equation~\eqref{rank} shows that the cusp coefficient survives
on shell in our Laurent representation, addressing the
question raised in Sec.~9.4 of Ref.~\cite{MonteiroRen2026}.

Only the $(8,8)$ sector probes the cusp form. At degree
sixteen Eq.~\eqref{four} gives a pure Eisenstein series in
$(4,12)$, $(6,10)$ and their conjugates.
In each group of eight momenta, label the first three
gluons positive and the other five negative. Call this
$(6,10)$ evaluation of $\mathcal K_{16;12}$ $A(\tau)$.
Now flip legs $4$ and $12$ from negative to positive to
obtain $B(\tau)$ in $(8,8)$ (Fig.~\ref{diagnostic}).
One flip would make both counts odd and the tensor
would vanish. One flip in each group preserves the
pairings across the two null directions.

The two rows have different pairing factors and different
massless coefficients $A_0=[q^0]A$ and $B_0=[q^0]B$.
Dividing each row by its own massless coefficient cancels
the pairing factors in Eq.~\eqref{rowfactor} and sets the
coefficient of $E_{12}$ to unity in both rows,
\begin{equation}
 \frac{A}{A_0}=E_{12},\qquad
 \frac{B}{B_0}=E_{12}+\lambda\Delta .
 \label{normalized}
\end{equation}
In fact, at fixed helicity multiplicities $(2a,2b)$, only
the monomial $P^aQ^b$ contributes upon polarization of
Eq.~\eqref{four}. The normalized ratios in Eq.~\eqref{normalized} are
therefore independent of the external momenta whenever
their denominators are nonzero.

Even $E_{12}$ has excited levels. Subtracting the two
normalized first excited coefficients isolates
$\lambda$, since $[q]\Delta=1$. With
$\mathscr H_{\rm 4D}=[q^0]\mathscr K_{\rm 4D}$ the annulus gives
\begin{align}
 \mathscr K_{\rm 4D}&=\mathscr H_{\rm 4D}
 \big[1+q\,\chi(u,v)+O(q^2)\big],\nonumber\\
 \chi(u,v)&=4(\cosh u-1)(\cosh v-1).
 \label{firstlevel}
\end{align}
Extracting $P^3Q^5$ and $P^4Q^4$ in
$\mathscr H_{\rm 4D}\chi$ and dividing by the corresponding
coefficients of $\mathscr H_{\rm 4D}$ gives $65520/691$
and $851760/4783$, respectively. Their difference determines
the answer at every level,
\begin{equation}
 \frac{B(\tau)}{B_0}-\frac{A(\tau)}{A_0}
 =\lambda\Delta(\tau),\quad\lambda\simeq83.26.
 \label{nulltest}
\end{equation}
The exact coefficient is $\lambda=275184000/3305053$.
The second level of the difference must therefore be
$-24$ times the first.

\begingroup\interlinepenalty=10000
Why do two flips suffice? For a general four-dimensional
field the same subtraction at degree \mbox{sixteen gives}
\begin{equation}
 \left[\mathscr H_{\rm 4D}
 \left(\chi-\frac{65520}{691}\right)\right]_{16}
 =\frac{P^4Q^4}{33168}.
 \label{poly}
\end{equation}
\endgroup
Let $\mathcal B(t_8,t_8,t_8,t_8)$ sum products of $t_8$ over
partitions of the sixteen labels into four unordered blocks
of four. Since $t_8(X^4)=48PQ$, the diagonal sum divided by
$16!$ is $(2PQ)^4/4!$. Writing
$\mathcal K_{16;12}^{(0)}=[q^0]\mathcal K_{16;12}$, we obtain
\begin{align}
 \left.\mathcal K_{16;12}\right|_{\rm 4D}
 &= E_{12}(\tau)\left.\mathcal K_{16;12}^{(0)}\right|_{\rm 4D}\nonumber\\
 &\quad+\frac{\Delta(\tau)}{32\cdot691}
 \mathcal B(t_8,t_8,t_8,t_8).
 \label{cusp}
\end{align}
The heat kernel fixes the first tensor. Each $t_8$ in the
second needs two gluons of each helicity. Six positive legs
can fill at most three blocks. The two flips in
Fig.~\ref{diagnostic} supply the last pair.

\par\goodbreak
\prlsec{Discussion}
A constant background retains the maximal explicit modular
weight sector of the one-loop correlator at every even
multiplicity. Selecting the highest power of proper time at
each field order removes nonlinear corrections to the
twist angle. On the scattering side the
Laurent subtraction in fermion cycles supplies the bosonic
determinant. Every modular direction in the resulting tensor
can be distinguished by four-dimensional gluons.

How much string data must one add to field theory?
Two weight-$w$ forms agreeing through $q^{r-1}$ differ by
an element of $\Delta^r M_{w-12r}$, since $\Delta$ has no
zeros in the upper half-plane~\cite{ZagierMF}. Thus we find
\begin{equation}
\begin{array}{c|ccc}
 \text{Levels retained}&0&0,1&0,1,2\\ \hline
 \text{Even tensors fixed through }n&14&26&38
\end{array}
\label{levels}
\end{equation}
At 28 points, for instance, the first excited level still
misses $\Delta^2$. The rank theorem guarantees that this
ambiguity matters on shell.

The oscillator factor $\mathscr K_{\rm 4D}/\mathscr H_{\rm 4D}$
also generates refined five-dimensional $1/4$-BPS
counts~\cite{BKT}. At each level $L$ its coefficient is
the signed, centered Hodge polynomial of
$\operatorname{Hilb}^L(T^4)$. It remains to interpret these
two gradings in the open-string spectrum.

The two flips isolate $\Delta$ in the sector of maximal
explicit weight. A change of modular basis preserves
Eq.~\eqref{rank}, but Fay identities and Koba--Nielsen integration
by parts can redistribute terms between explicit weights~\cite{Rodriguez:2023qir,Zhang:2024yfp}.
The next step is to repeat the two flips after reducing all
sectors to a common worldsheet basis. Whether the cusp
contribution survives integration remains open.
For closed strings, modular graph forms~\cite{Dorigoni:2021ngn,Dorigoni:2022npe}
and genus-one integration methods~\cite{DHokerGreenIntegral,DoroudianiIntegral,ClaasenDoroudiani}
offer tools for this last step.

\section*{Acknowledgments}
We thank Oliver Schlotterer and Gang Yang for helpful discussions.
The authors used OpenAI tools (GPT-6 Astra and Codex)
to assist with derivations, code, computational checks
and manuscript preparation.
The authors take responsibility for the manuscript.
The work
of S.H. is supported by the National Natural Science Foundation of China under
Grant Nos.~12225510 and 12247103, and by the New Cornerstone Science
Foundation. Y.Z.'s work is supported by the National Natural Science
Foundation of China under Grant No.~12405086 and by the Ningbo Science \& Technology Bureau under program grant No.~2024DJRC010009.

\bibliography{refs}
\onecolumngrid
\clearpage
\twocolumngrid
\section*{End Matter}
\prlsec{The first nonconstant modular forms}
At eight and ten points the expansion of Eq.~\eqref{gen}
takes the form $G_4\mathcal S_8$ and $G_6\mathcal H_{10}$.
Let $\mathcal B$ sum over partitions of the labels into blocks
of the indicated sizes. Count permutations of identical
blocks only once. For instance, $\mathcal B(t_8,t_8)$ has
$\binom84/2=35$ terms. Define $t_4(A,B)=\tr(AB)/2$ and
$D_n(X^n)=n![\epsilon^n]\det(1+\epsilon X)$. Then
\begin{align}
 \mathcal S_8&=3\mathcal B(t_8,t_8)-\tfrac32 D_8,\nonumber\\
 \mathcal H_{10}&=\tfrac53\mathcal B(t_4,\mathcal S_8)-5D_{10}.
 \label{lowtensors}
\end{align}
One way to derive these expressions is to expand
$Z$ in Eq.~\eqref{gen}, reduce the spin polynomial modulo
$p(x)$ and take minus its $x^2$ coefficient. The determinant
terms can be collected using
\[
 \log\det(1+\epsilon X)
 =-\sum_{j\geq1}\frac{\epsilon^{2j}}{2j}\tr X^{2j}.
\]
For a single active plane $D_8$ vanishes and
$t_8(X_b^4)/4!=b^4/8$. The two identical blocks give
$\mathcal S_8(X_b^8)/8!=3(b^4/8)^2/2$, as required by
Eq.~\eqref{oneplane}.

\prlsec{Modular completeness in four dimensions}
The goal is to realize every modular form at the required
weight by a linear combination of helicity rows.
Let $n=2k+4$, $k\geq2$, and denote the span of
$C_{k+2-b,b}$ for $2\leq b\leq k$ by $\mathscr V_k$.
The proof of the spanning statement in the Letter amounts to
\begin{equation}
 M_{2k}=\mathfrak S[M_n(\Gamma_0(2))]
 \subseteq\mathscr V_k\subseteq M_{2k}.
 \label{chain}
\end{equation}
The last inclusion follows directly from Eq.~\eqref{four}.
Mark $\Omega=\pi i$, whose stabilizer is $\Gamma_0(2)$.
For a weight-$n$ form with this marked half-period, the three
translates correspond to the three choices $\Omega_\nu$.
For any $f\in M_{2k}$ the factors $p'(x_\nu)$ cancel the
denominators in Eq.~\eqref{spin}, giving a right inverse,
\begin{equation}
 \mathfrak S\!\left[\tfrac13p'(\wp(\Omega))f\right]=f .
 \label{inverse}
\end{equation}
The preimage is holomorphic at
the cusps because all three half-period values have regular
expansions in $q^{1/2}$. It remains to show the middle
inclusion, which also establishes holomorphy of the image.

\prlsubsec{Changing the helicity rows}
Introduce coefficients $\mathscr D_h$ through
\begin{equation}
 \sum_{h\geq0}\mathscr D_h P^h
 =-\frac{2}{u^3\wp'(u)}
 =\frac{1}{1-\sum_{j\geq2}(j-1)c_jP^j}.
 \label{aux}
\end{equation}
The zeta addition formula yields
\begin{equation}
 \frac{C_{k+2-b,b}}{2}=\sum_{j=b}^k
 \left[\binom{2j-1}{2b-2}-\binom{2j-1}{2b}\right]
 G_{2j}\mathscr D_{k-j}.
 \label{tri}
\end{equation}
The diagonal $2b-1$ is nonzero. Thus the products
$G_{2j}\mathscr D_{k-j}$ span exactly $\mathscr V_k$,
even when the rows are dependent. Equation~\eqref{aux}
also expresses $\mathscr D_k$ as a sum of these products.

\prlsubsec{Tracing the level-two basis}
For even $m\geq4$ set
$\Phi_m(z)=\sum_{\lambda\in\Lambda}(z+\lambda)^{-m}$
on the spectral lattice of $\wp$, and $\Phi_2=\wp$.
Mark $\Omega=\pi i$. For each translate replace this
point by $\Omega_\nu$ in the spin sum. The half-period
addition formula gives
\begin{align}
 \mathfrak S[\wp(u+\Omega)]
 &=\frac{p'(\wp(u))}{p(\wp(u))}
 =\frac{d}{du}\left(-\frac{2}{\wp'(u)}\right),\nonumber\\
 \mathfrak S[\Phi_m(\Omega)]&=\mathscr D_{(m-4)/2},
 \qquad m\geq4.
 \label{trace}
\end{align}
The second line follows by matching $u^{m-2}$ on both
sides. In particular the coefficient of $\mathscr D_h$ in
this comparison has the same factor $m-1$ on both sides.

The two Eisenstein series at the cusps of $\Gamma_0(2)$
can be chosen as
\begin{align}
 A_m&=\Phi_m(\Omega)=2^mG_m(2\tau)-G_m(\tau),\nonumber\\
 B_m&=G_m-A_m/(2^m-1).
 \label{twoE}
\end{align}
Here $A_m$ vanishes at zero and $B_m$ at infinity.
Fukuhara and Yang~\cite{FukuharaYang2007} give the
following basis of the weight-$n$ cusp space, with
their parameter $w=n-2$,
\begin{equation}
 B_{2j+2}A_{n-2j-2},\qquad
 1\leq j\leq\lfloor(n-4)/4\rfloor.
 \label{FY}
\end{equation}
The factors have weight at least four. Tracing $A_n$
and $B_n$ gives multiples of $\mathscr D_k$, while
$G_r A_s$ gives $G_r\mathscr D_{(s-4)/2}$ for $r+s=n$.

Only $A_rA_s$ remains. Before evaluation at $\Omega$,
match the principal part of $\Phi_r(z)\Phi_s(z)$ by a
sum of $\Phi_n(z)$ and multiples of
$G_{n-m}\Phi_m(z)$ with $2\le m\le\max(r,s)$ even.
The difference is elliptic without poles and hence
constant in $z$. Both this constant and $\Phi_2$ vanish
under $\mathfrak S$. Every surviving term therefore
maps to $\mathscr D_k$ or to one of the products in
Eq.~\eqref{tri}. This proves Eq.~\eqref{chain}.

\prlsubsec{One set of momenta for all rows}
Take the metric $\operatorname{diag}(-1,1,-1,1)$, equivalent
to complex Minkowski coordinates after multiplying the
third coordinate by $i$. For $m=n/2$ choose $m$ momenta in each
direction $D=A,B$ with $k_i=s_iK_D$ and
\begin{align}
 2K_A&=(1,0,0,1),\quad 2K_B=(1,0,0,-1),\nonumber\\
 2e_A^+&=2e_B^-=(0,-1,1,0),\nonumber\\
 2e_B^+&=2e_A^-=(0,1,1,0).
 \label{directions}
\end{align}
The scales in each group are $1,\ldots,1,1-m$. Every
polarization is null and orthogonal to both directions.
For $f_D^\chi=K_D\wedge e_D^\chi$ one obtains
\begin{equation}
 \tfrac12\tr(f_A^\chi f_B^\chi)=-\tfrac14,\quad
 \tr(f_D^\chi f_D^\chi)=\tr(f_D^+ f_{D'}^-)=0 .
 \label{pairings}
\end{equation}
Place the two exceptional scales in the negative set and
choose $a$ positive and $b$ negative labels in each group,
$a+b=m$. A term in the multilinear part of $P^aQ^b$
can survive only if each pair joins opposite groups with
equal helicity. Each surviving term contains all the scales
once and gives $(m-1)^2(-1/4)^m$. There are $a!$ bijections between the positive legs of
the two groups and $b!$ between the negative legs.
Permuting the $a$ factors of $P$ and $b$ factors of $Q$
contributes a second $a!b!$. The factor of $n!$ in
Eq.~\eqref{gen} cancels against the one in Eq.~\eqref{polarize},
giving Eq.~\eqref{rowfactor}. These external
states also embed in ten dimensions, where the same
rank follows from the upper bound in Eq.~\eqref{sector}.

\prlsec{An independent check of the two flips}
A separate check follows by expanding the denominator of
Eq.~\eqref{four} at degree sixteen. One obtains
\begin{align}
 C_{26}&=22G_{12},\qquad C_{35}=308G_{12},\nonumber\\
 C_{44}&=594G_{12}+18G_4^3 .
 \label{direct16}
\end{align}
The $(4,12)$ and $(6,10)$ configurations are purely
Eisenstein. Only the $(8,8)$ row contains a second form.
In fact, the three rows of Eq.~\eqref{direct16} follow from
\begin{align}
 C_{26}/2 &= c_6,\quad C_{35}/2=c_6+2c_2c_4+c_3^2,\nonumber\\
 C_{44}/2 &= c_6+2c_2c_4+2c_3^2+c_2^3
\end{align}
using $c_4=3G_4^2$ and $143G_{12}=18G_4^3+25G_6^2$.
The identity
\begin{equation}
 G_4^3=\tfrac{7007}{1382}G_{12}+
 \tfrac{\Delta}{864\cdot691}
\end{equation}
gives the coefficient $18/(864\cdot691)=1/33168$
of $\Delta$ in $C_{44}$ without using the heat kernel.
Dividing by $[q^0]C_{44}=4783/13208832000$ yields
$\lambda=275184000/3305053$ in Eq.~\eqref{nulltest}.

In each group of eight, $A$ assigns positive helicity to
the first three legs and $B$ to the first four. The number
of pairings thus changes along with the helicities.
Equation~\eqref{rowfactor} gives
$A=(99225/256)C_{35}$ and $B=(3969/16)C_{44}$.
Multiplying Eq.~\eqref{nulltest} by $B_0$ gives
\begin{equation}
 B(\tau)-\frac{B_0}{A_0}A(\tau)=
 \frac{1323}{176896}\Delta(\tau),
 \qquad \frac{B_0}{A_0}=\frac{172188}{120925}.
 \label{physicalnull}
\end{equation}
The SYM heat kernel fixes the ratio $B_0/A_0$ without
any excited-level information. The first excited level
then determines the coefficient on the right. As a check,
the second level must give $-24$ times the first, by the
product expansion of $\Delta$.

\onecolumngrid
\clearpage
\begin{center}
{\large\bfseries SUPPLEMENTAL MATERIAL}\\[3pt]
{\bfseries Modular Structure of One-Loop Superstring Correlators from Constant Background Fields}
\end{center}
\appendix
\setcounter{secnumdepth}{2}
\setcounter{equation}{0}
\renewcommand{\thesection}{S\arabic{section}}
\renewcommand{\thesubsection}{\thesection.\arabic{subsection}}
\renewcommand{\theequation}{\thesection.\arabic{equation}}
\renewcommand{\theHequation}{supp.\arabic{section}.\arabic{equation}}
\makeatletter
\let\p@subsection\@empty
\makeatother
\setlength{\abovedisplayskip}{6pt plus 2pt minus 2pt}
\setlength{\belowdisplayskip}{6pt plus 2pt minus 2pt}
\section{Closed cycles and normalization}\label{conv}
\subsection{Laurent convention}
We take $2\alpha'=1$, $c=2\pi i$, $z_{ij}=z_i-z_j$, and use theta functions
with periods $1,\tau$ in their first argument. The spectral lattice is
$\Lambda=c(\mathbb Z+\tau\mathbb Z)$. For the gluon vertex and the
Kronecker--Eisenstein kernel we use~\cite{LeeSchlotterer2018,MafraSchlotterer2019PartII,MafraSchlotterer2020}
\begin{align}
 V_i^{(0)}&=\frac{1}{c}:\!\left(ie_i\cdot\partial\mathsf X+
 \tfrac12 f_{i,\mu\nu}\psi^\mu\psi^\nu\right)e^{ik_i\cdot\mathsf X}\!:,
 \qquad f_{i,\mu\nu}=k_{i,\mu}e_{i,\nu}-e_{i,\mu}k_{i,\nu},\\
 F(z,\eta)&=\frac{\theta_1'(0)\theta_1(z+\eta/c)}
 {c\,\theta_1(z)\theta_1(\eta/c)}
 =\sum_{r\geq0}\eta^{r-1}g^{(r)}(z,\tau),
 \qquad g^{(0)}=1,\quad g^{(1)}=c^{-1}\partial_z\log\theta_1(z).
\end{align}
A directed cycle $C=(i_1,\ldots,i_m)$ carries
$-\tfrac12\tr(f_{i_1}\cdots f_{i_m})$ times the product of Szeg\H{o}
kernels each rescaled by $1/c$. The $f_i$ inside traces have one index
raised. Normal ordering excludes one-cycles. For $\nu=2,3,4$ the
rescaled kernel is $F(z,\Omega_\nu)$ up to a phase exponential in $z$,
where $(\Omega_2,\Omega_3,\Omega_4)=c(1,1+\tau,\tau)/2$.
Since $\sum_{(ij)\in C}z_{ij}=0$, the phase cancels and the product equals
$W_C(\Omega_\nu)$ in Eq.~\eqref{cycle}. The same cancellation makes
$W_C$ elliptic in $\eta$, since $F(z,\eta+c)=F(z,\eta)$ and
$F(z,\eta+c\tau)=e^{-2\pi i z}F(z,\eta)$. Its only possible pole
modulo $\Lambda$ is at zero. In particular its residue $V_{m-1}(C)$ vanishes.

Write $\wp$ for the Weierstrass function of $\Lambda$ and
$G_{2j}=\sum_{\lambda\in\Lambda\setminus\{0\}}\lambda^{-2j}$ for $j\geq2$.
Our Fourier and Laurent conventions are
\begin{equation}
 G_{2j}=-\frac{B_{2j}}{(2j)!}
  +\frac{2}{(2j-1)!}\sum_{L\geq1}\sigma_{2j-1}(L)q^L,\qquad
 \wp(\eta)=\eta^{-2}+\sum_{j\geq2}(2j-1)G_{2j}\eta^{2j-2},
 \label{fourier}
\end{equation}
where $B_m$ are Bernoulli numbers and $\sigma_s(L)=\sum_{d\mid L}d^s$.
To reconstruct the closed cycle, put
$\mathfrak h_0=1$, $\mathfrak h_1=0$, $\mathfrak h_2=\wp$ and
\begin{equation}
 \mathfrak h_j(\eta)=\frac{(-1)^{j-2}}{(j-1)!}
 \partial_\eta^{j-2}\wp(\eta)-
 \begin{cases}G_j,&j\geq4\text{ even},\\0,&j\text{ odd},\end{cases}
 \qquad j\geq3.
 \label{hdef}
\end{equation}
The subtraction removes the constant term of each normalized derivative.
The difference $W_C-\sum_{r=0}^m V_r(C)\mathfrak h_{m-r}$ has neither
poles nor a constant term and hence vanishes
\cite{Dolan:2007eh,Tsuchiya:2017joo,Tsuchiya,DHoker:2025jgb}.
At $x_\nu=\wp(\Omega_\nu)$ the relation
$(\wp')^2=4p(\wp)$ gives $p(x_\nu)=0$.
All odd $\mathfrak h_j$ vanish there. Using $\wp''=6\wp^2-30G_4$
gives $h_2=x$, $h_4=x^2-6G_4$ and $h_6=6G_4x+20G_6$,
where $h_j(x_\nu)=\mathfrak h_j(\Omega_\nu)$.
\subsection{Normalization of the cycle sum}
The even-spin weights, normalized to have moments $0,0,1$ on $1,x,x^2$,
are $1/p'(x_\nu)$ by interpolation. Their theta representation is given
in Eq.~\eqref{thetaweights} below. Keeping the conventional $1/2$ in the even-spin
projection gives the raw RNS normalization.
With $\mathcal P_n=n![\epsilon^n]\mathfrak S[Z]$ the conventions are
\begin{equation}
 \mathcal K^{\rm RNS,proj}_{n;n-4}(X^n)=\tfrac12\mathcal P_n(X^n),
 \qquad \mathcal K_{n;n-4}(X^n)=-2\mathcal K^{\rm RNS,proj}_{n;n-4}(X^n)
 =-\mathcal P_n(X^n).
\end{equation}
The sign is fixed by $t_8$ in the Letter. Independently, using the scaled
periods supplies $c^{-n}$ from the vertices and $c^4$ from the spin weights.
For $a_m$ directed cycles of each length $m$, cyclic rotation and the
exchange of identical cycles give $n!/\prod_m m^{a_m}a_m!$ covers.
Reversal is distinct except for length two. The exponential in
Eq.~\eqref{gen} follows by summing the $a_m$ independently.
For a repeated tensor of degree $m$ one has
$\mathcal B(T,\ldots,T)(X^{rm})/(rm)!=(T(X^m)/m!)^r/r!$.
For distinct block types the corresponding factors multiply.
This gives the diagonal normalization in Eqs.~\eqref{lowtensors}
and \eqref{cusp}. The constant terms of $G_4$ and $G_6$ are
$1/720$ and $-1/30240$. The comparison with Ref.~\cite{PaperI}
concerns these tensors in the nodal limit.
\section{From the annulus to polarized tensors}\label{ann}
\subsection{The two determinants}
The Laurent subtraction in Eq.~\eqref{hdef} gives Eq.~\eqref{latticemain}
by evaluating at $\eta=\Omega_\nu$. Even at $m=2$ the paired summands
fall as $O(|\lambda|^{-3})$. The theta shift by $\Omega_\nu/c$
in Eq.~\eqref{plane} produces an exponential linear in the argument
whose second logarithmic derivative vanishes. The additive constant
relating $-\partial_y^2\log\theta_1(y/c)$ to $\wp(y)$ cancels between
the two theta functions. This yields Eq.~\eqref{logderiv}.
Equivalently, squaring the Szeg\H{o} kernel gives
$\phi_\nu(y)=y\sqrt{\wp(y)-x_\nu}$ with the branch fixed at zero.
The bosonic factor has the product expansion
\begin{equation}
 \frac{\xi\theta_1'(0)}{\theta_1(\xi)}
 =\frac{y/2}{\sinh(y/2)}
 \prod_{l\geq1}\frac{(1-q^l)^2}{(1-e^yq^l)(1-e^{-y}q^l)} .
\end{equation}
The prefactor is the orbital response of the massless multiplet.
\subsection{Boundary angles and the power of proper time}
The half-period differences expressed in theta constants give
\begin{equation}
 \frac{1}{p'(x_\nu)}=c^4(-1)^\nu
 \frac{\theta_\nu(0)^4}{\theta_1'(0)^4}.
 \label{thetaweights}
\end{equation}
For example, $x_2-x_3=(c^{-2}\pi^2)\theta_4(0)^4$ and
$x_2-x_4=(c^{-2}\pi^2)\theta_3(0)^4$, with
$\theta_1'(0)=\pi\theta_2(0)\theta_3(0)\theta_4(0)$.
Inserting Eq.~\eqref{det} gives
\begin{equation}
 \mathscr K_{\rm top}(\boldsymbol y;\tau)
 =c^4\theta_1'(0)\left(\prod_{i=1}^5 \xi_i\right)
 \sum_{\nu=2}^4\frac{(-1)^{\nu-1}}{\theta_\nu(0)}
 \prod_{i=1}^5\frac{\theta_\nu(\xi_i)}{\theta_1(\xi_i)},\qquad \xi_i=y_i/c .
 \label{toptheta}
\end{equation}
Each vanishing plane is understood by continuity. For the background
on one boundary the rotation eigenvalues
$(1\pm ib_i)/(1\mp ib_i)$ give $\alpha_i=\arctan b_i$
\cite{Abouelsaood:1986gd,Bachas:1992bh,Tseytlin}.
With $\tau=iT$, remove the common normalization and measure
$(c_1/2)dT/T^2$ of Ref.~\cite{Tseytlin} and exclude the separate
zero-mode term proportional to $\prod_i b_i$. The even-spin part is
\begin{equation}
 \mathcal I_{\rm ev}=
 iT\frac{\theta_1'(0)}{\pi}\left(\prod_i b_i\right)
 \sum_{\nu=2}^4\frac{(-1)^\nu}{\theta_\nu(0)}
 \prod_i\frac{\theta_\nu(iT\alpha_i/\pi)}{\theta_1(iT\alpha_i/\pi)} .
 \label{annulus}
\end{equation}
We use the magnetic four-plane result of Eq.~(2.38) of
Ref.~\cite{Tseytlin} and the Euclidean five-plane prescription of its
Eq.~(2.41). We normalize the latter by the four-plane limit,
$iT\theta_1'(0)b_5/[\pi\theta_1(iT\alpha_5/\pi)]\to1$ as $b_5\to0$.
Substitution of $y_i=-2T\alpha_i$ in Eq.~\eqref{toptheta} yields
Eq.~\eqref{master}, since the single-plane factors are even.

More explicitly, write $K_m(\boldsymbol b)=\mathcal K_{m;m-4}(X_b^m;\tau)/m!$.
This is homogeneous of degree $m$ in the field. At fixed Fourier level
the full field coefficient reads
\begin{equation}
 [\epsilon^n]\mathcal I_{\rm ev}(\epsilon\boldsymbol b,T)=
 -\sum_{\substack{4\le m\le n\\m\ {\rm even}}}(2T)^{m-4}
 [\epsilon^n]\left\{\prod_i\frac{\epsilon b_i}{\alpha_i(\epsilon)}
 K_m(\boldsymbol\alpha(\epsilon))\right\},
 \qquad \alpha_i(\epsilon)=\arctan(\epsilon b_i).
\end{equation}
For $m=n$ the coefficient in braces is $K_n(\boldsymbol b)$.
All lower $m$ carry smaller powers of $T$. This proves the extraction,
including orders for which the coefficient vanishes.
Five eigenvalue pairs suffice on a dense set
of ten-dimensional complex antisymmetric matrices. Polynomiality
then fixes all ten-dimensional values. Terms such as $D_{12}$,
which vanish identically in ten dimensions, cannot be determined
from this background alone.

\subsection{Nodal limit at fixed spectral variables}
At $q=0$ one has $\wp(y)=1/12+1/[4\sinh^2(y/2)]$ and
$p(x)=(x-r)^2(x-s)$ with $r=1/12$, $s=-1/6$. For
$Z(x)=\prod_i y_i\sqrt{\wp(y_i)-x}$, interpolation at the repeated
root gives
\begin{equation}
 -\lim_{q\to0}\mathfrak S[Z]=
 -\frac{Z(s)-Z(r)-(s-r)Z'(r)}{(s-r)^2}
 =16 Z(r)-4 Z'(r)-16 Z(s).
\end{equation}
Direct evaluation gives $Z(r)=A_{\rm orb}$, $Z(s)=A_{\rm orb}S/8$ and
$Z'(r)=A_{\rm orb}(5-\sum_i\cosh y_i)$ with the factors of Eq.~\eqref{heat}.
This recovers the parity-even SYM heat kernel~\cite{CT,Tseytlin}.
The spectral variables are held fixed in this limit. Holding the
dimensionless boundary fields fixed while taking $T$ large would
also scale the arguments of the heat kernel.

\section{Identities for the four-dimensional rank proof}\label{rankproof}
\subsection{Reduction to two chiral variables}
On the complexified Lorentz algebra in four dimensions, the two
$\mathfrak{sl}_2$ factors act on the two spinor indices of a vector.
Their eigenvalues $\pm u,\pm v$ give the two pairs
$\pm(u+v),\pm(u-v)$ on vectors. With $z_\pm=(u\pm v)/c$ and the
remaining three planes set to zero in Eq.~\eqref{vac}, the Riemann identity
\begin{equation}
 \sum_{\nu=2}^4 (-1)^{\nu-1}\theta_\nu(0)^2
 \theta_\nu(z_+)\theta_\nu(z_-)
 =2\theta_1(u/c)^2\theta_1(v/c)^2
\end{equation}
reduces Eqs.~\eqref{spin} and \eqref{thetaweights} to
\begin{equation}
 \mathscr K_{\rm 4D}
 =\frac{2c^2(u^2-v^2)\theta_1(u/c)^2\theta_1(v/c)^2}
 {\theta_1'(0)^2\theta_1(z_+)\theta_1(z_-)}
 =2(u^2-v^2)\frac{\sigma(u)^2\sigma(v)^2}{\sigma(u+v)\sigma(u-v)}
 =\frac{2(u^2-v^2)}{\wp(v)-\wp(u)} .
 \label{fourtheta}
\end{equation}
Here $\sigma$ is the Weierstrass sigma function of $\Lambda$,
normalized by $\sigma'(0)=1$. The exponential prefactors cancel by
$(u+v)^2+(u-v)^2=2u^2+2v^2$. The last equality is the sigma addition
formula. Expanding $\wp$ by Eq.~\eqref{fourier} and canceling
$P-Q$ before series division yields Eq.~\eqref{four}.
The first terms in Eq.~\eqref{lowfour}
also check the normalizations in Eq.~\eqref{lowtensors}.

\subsection{All-weight four-dimensional completeness}
\label{sm:subsec:complete}

For $n=2k+4$, write $\mathscr D(P)=\sum_{h\ge0}\mathscr D_h P^h$
as in Eq.~\eqref{aux}. Its first coefficients are
$\mathscr D_0=1,\ \mathscr D_1=0,\ \mathscr D_2=3G_4$.

The zeta addition formula
\begin{equation}
\zeta(u+v)+\zeta(u-v)-2\zeta(u)
=\frac{\wp'(u)}{\wp(u)-\wp(v)}
\end{equation}
allows us to rewrite
Eq.~\eqref{fourtheta}.
Substituting
$\zeta(u)=u^{-1}-\sum_{j\geq2}G_{2j}u^{2j-1}$
gives
\begin{equation}
\frac{\mathscr K_{\rm 4D}}{2\mathscr D(P)}
=
PQ-(P-Q)
\sum_{j\geq2}G_{2j}
\sum_{l=1}^{j-1}
\binom{2j-1}{2l}P^{j+1-l}Q^l.
\label{eq:zeta}
\end{equation}
For $a+b=k+2$, $2\leq b\leq k$, the two terms in $P-Q$
give the two binomial coefficients in Eq.~\eqref{tri}.
The term $PQ\mathscr D(P)$ has $b=1$ and drops out.
In particular the triangular argument uses no assumption of
linear independence of the modular products.

\paragraph{Half-period traces.}
For $g\in M_n(\Gamma_0(2))$ put
$\mathfrak S[g]=\sum_{\nu=2}^4g_\nu/p'(x_\nu)$, where $g_\nu$
are its three translates. Permuting the half-periods gives
level one and weight $n-4$.
The half-period addition formula gives
\begin{equation}
\wp(u+\Omega_\nu)
=x_\nu+\frac{p'(x_\nu)}{\wp(u)-x_\nu}.
\end{equation}
Summing with weights $1/p'(x_\nu)$ gives
$\sum_\nu 1/(\wp(u)-x_\nu)=p'(\wp(u))/p(\wp(u))$.
By $(\wp')^2=4p(\wp)$ this is the derivative in Eq.~\eqref{trace}.
The $u^{m-2}$ coefficients on the two sides are
$(m-1)\mathfrak S[\Phi_m(\Omega)]$ and $(m-1)\mathscr D_{(m-4)/2}$ for even $m\geq4$.
Here $\Phi_m$ is unsubtracted. A constant drops out of a single
trace but can contribute inside a product.
The expression for $A_m$ in Eq.~\eqref{twoE} follows by separating
lattice vectors with odd first coordinate and even second coordinate.
At infinity $A_m$ has constant term $(2^m-1)G_m^{(0)}$. Under the weight-$m$ slash action of inversion, $A_m$ becomes $G_m(\tau/2)-G_m(\tau)$. Hence the constant term of $A_m$ vanishes at
the cusp zero, whereas that of $B_m$
vanishes at infinity.
They therefore form a basis of the Eisenstein subspace
of $M_m(\Gamma_0(2))$.

For the products in Eq.~\eqref{FY}, take even $r,s\geq4$
with $r+s=n$. The expansion
\begin{equation}
\Phi_r(z)=z^{-r}
+\sum_{l\geq0}
\binom{r+2l-1}{2l}
G_{r+2l}z^{2l}
\end{equation}
determines the principal part of
$\Phi_r(z)\Phi_s(z)$.
Matching all poles gives, modulo a
constant independent of $z$,
\begin{equation}
\Phi_r(z)\Phi_s(z) \equiv{}\Phi_n(z) +\sum_{\substack{2\leq m\leq s\\m\ {\rm even}}} \binom{n-m-1}{s-m} G_{n-m}\Phi_m(z) +\sum_{\substack{2\leq m\leq r\\m\ {\rm even}}} \binom{n-m-1}{r-m} G_{n-m}\Phi_m(z).
\label{eq:principal}
\end{equation}
Tracing at $\Omega$ kills the constant and $\Phi_2$. Equation~\eqref{trace}
maps the other terms into $\mathscr V_k$. Together with
$\mathfrak S[A_n]=\mathscr D_k$,
$\mathfrak S[B_n]=-\mathscr D_k/(2^n-1)$ and
$\mathfrak S[G_rA_s]=G_r\mathscr D_{(s-4)/2}$, this proves Eq.~\eqref{chain}.
\section{The first excited level and the sixteen-point test}\label{excited}
\subsection{The oscillator expansion}
The degeneration of Eq.~\eqref{fourtheta} is
\begin{equation}
 \mathscr H_{\rm 4D}
 =4(u^2-v^2)\frac{(\cosh u-1)(\cosh v-1)}{\cosh u-\cosh v}.
 \label{heat4}
\end{equation}
To obtain the oscillator expansion, cancel $2PQ$ before taking the
ratio of $\mathscr K_{\rm 4D}$ and $\mathscr H_{\rm 4D}$.
Integrating $\partial_y^2\log\sigma(y)=-\wp(y)$ twice with the
normalization at zero gives
$\log(\sigma(y)/y)=-\sum_{k\geq2}G_{2k}y^{2k}/(2k)$.
In Eq.~\eqref{fourtheta} only monomials involving
both chiralities survive in the logarithm after removing $2PQ$.
Subtracting the constant Fourier term and using Eq.~\eqref{fourier} yields
\begin{equation}
 \log\frac{\mathscr K_{\rm 4D}}{\mathscr H_{\rm 4D}}
 =4\sum_{a,b\geq1}\frac{P^aQ^b}{(2a)!(2b)!}
 \sum_{L\geq1}\sigma_{2a+2b-1}(L)q^L
 =\sum_{j\geq1}\frac{q^j}{j(1-q^j)}\,\chi(ju,jv).
 \label{char}
\end{equation}
The last step sums over the divisor $j$ of $L$. The first term
in the logarithm is $q\chi(u,v)$, as in Eq.~\eqref{firstlevel}.

To compare with refined BPS counting, set $(p,y,u)_{\rm ref}=(q,e^u,e^v)$ in
Eq.~(3.1) of Ref.~\cite{BKT}. The logarithm of its product gives
Eq.~\eqref{char}, since $(e^u+e^{-u}-2)(e^v+e^{-v}-2)=\chi(u,v)$. Thus
$[q^L](\mathscr K_{\rm 4D}/\mathscr H_{\rm 4D})=
\sum_{r,s}(-1)^{r+s}h^{r,s}e^{(r-L)u+(s-L)v}$,
where $h^{r,s}$ are the Hodge numbers of the Hilbert scheme of $L$ points on $T^4$.
This equality of characters does not identify the two state spaces.

\subsection{Helicity coefficients at sixteen points}
At weight twelve, Eq.~\eqref{fourier} gives $G_{12}^{(0)}=691/1307674368000$,
$[q]E_{12}=65520/691$ and
$\Delta=216000(G_4^3-49G_6^2/20)$.
Define $H_{ab}=[P^aQ^b]\mathscr H_{\rm 4D}$ at all degrees.
For $a+b=8$ write $C_{ab}=H_{ab}E_{12}+R_{ab}\Delta$ and
$J_{ab}=[q]C_{ab}$. Equation~\eqref{firstlevel} gives
\begin{equation}
 J_{ab}=\sum_{i=1}^{a-1}\sum_{j=1}^{b-1}
 \frac{4H_{a-i,b-j}}{(2i)!(2j)!},\qquad
 R_{ab}=J_{ab}-(65520/691)H_{ab}.
\end{equation}
Multiplying each diagonal coefficient by $F_{ab}=49(a!b!)^2/4^8$
gives its value on the external states of Eq.~\eqref{rowfactor}.
Exchanging $a$ and $b$ gives the remaining rows.
\begin{center}
\renewcommand{\arraystretch}{1.2}
\begin{tabular}{ccrrrr}
\toprule
$(n_+,n_-)$ & $(a,b)$ & $H_{ab}$ & $J_{ab}$ & $R_{ab}$ & $F_{ab}$\\
\midrule
$(4,12)$ & $(2,6)$ & $691/59439744000$ & $1/907200$ & $0$ & $99225/64$\\
$(6,10)$ & $(3,5)$ & $691/4245696000$ & $1/64800$ & $0$ & $99225/256$\\
$(8,8)$ & $(4,4)$ & $4783/13208832000$ & $13/201600$ & $1/33168$ & $3969/16$\\
\bottomrule
\end{tabular}
\end{center}
The ratios $J_{35}/H_{35}$ and $J_{44}/H_{44}$ determine the
two first excited coefficients in Fig.~\ref{diagnostic}. In particular,
\begin{equation}
 C_{44}-\frac{H_{44}}{H_{35}}C_{35}=\frac{\Delta}{33168},
 \qquad
 \det\begin{pmatrix}H_{35}&J_{35}\\ H_{44}&J_{44}\end{pmatrix}
 =\frac1{203793408000}.
 \label{matrix}
\end{equation}
The determinant on the two external states is $F_{35}F_{44}/203793408000=1029/2181038080$.
It is nonzero at fixed momenta. Finally, $(2^4/4!)/(32\cdot691)=1/33168$ converts
the four-block tensor in Eq.~\eqref{cusp} to the diagonal coefficient in Eq.~\eqref{matrix}.

\end{document}